\documentclass[english]{cccconf}
\usepackage{graphicx}
\usepackage[comma,numbers,square,sort&compress]{natbib}
\usepackage{epstopdf}
\usepackage{amsmath,amssymb,amsfonts}
\usepackage{algorithm}
\usepackage{algorithmic}

\usepackage{amsthm}
\usepackage{subcaption}
\usepackage{tabularx}
\usepackage{multirow}
\usepackage{verbatim}
\usepackage{booktabs}
\usepackage{mathrsfs}
\usepackage{xcolor}
\usepackage{url}

\usepackage{multirow}
\usepackage{graphicx}
\usepackage{subcaption}
\usepackage{booktabs}
\usepackage{float}
\usepackage{placeins}
\usepackage{amsmath}
\usepackage{svg}
\usepackage[hidelinks]{hyperref}

\begin{document}

\title{Flywheel Energy Storage for Marine Propulsion: A Simulation-Based Comparison of Electromechanical and Electrical Integration}

\author{
Zonghao Yan\aref{ucl},
Ningwei Bai\aref{ucl},
Hanbo Ma\aref{ucl,manchester},
Bo Liu\aref{suat},
Yi Dong\aref{liverpool},
Zilin Wang\aref{ucl,hit},
Yiqiao Xu\aref{chder},
Qichen Yin\aref{ucl},
Zhuang Jiang\aref{ucl},
Zezhi Tang\aref{ucl}\textsuperscript{*}
}

\affiliation[ucl]{Department of Computer Science, University College London, London, WC1E 6EA, U.K.\email{zezhi.tang@ucl.ac.uk}}

\affiliation[manchester]{Department of Electrical and Electronic Engineering, The University of Manchester, Manchester, M13 9PL, U.K.}

\affiliation[suat]{Faculty of Computer Science and Control Engineering, Shenzhen University of Advanced Technology, Shenzhen, 518107, China.}

\affiliation[liverpool]{Department of Artificial Intelligence, School of Computer Science and Informatics, University of Liverpool, Liverpool, L69 3BX, U.K.}

\affiliation[hit]{Department of Control Science and Engineering, School of Astronautics, Harbin Institute of Technology, Harbin, 150001, China.}

\affiliation[chder]{Huadian Electric Power Research Institute Co., Ltd., Hangzhou, 310030, China.}

\maketitle

\begin{abstract}
Due to rapidly changing sea states, sudden load variations can occur in propulsion systems during ship manoeuvring, which can cause transient speed deviations, voltage drops, and other related disturbances. To address this problem, flywheel energy storage systems (FESSs) are introduced into the propulsion system as a promising solution characterised by their rapid discharge capability and long cycle life. This study compares two methods of integrating FESSs into propulsion systems: electromechanical (EM) and purely electrical (EL) integration, which provide shaft-side torque support and DC-bus power support, respectively. Two system-level models are built in MATLAB/Simulink with matched principal hardware parameters, flywheel storage capacities, and initial conditions. The transient performance of both models is evaluated under 30\%, 60\%, and 100\% torque loads, and a 50-ms 200\% overload followed by a 100\% torque load. Compared with EL, EM achieves 45.95\% and 40.85\% lower maximum propulsion motor speed drops under full-load and overload conditions, respectively, while reducing the corresponding speed integral absolute errors by 58.24\% and 44.87\%. Within the first 0.1 s after load application, the peak propulsion motor q-axis current of EM is lower than that of EL under both conditions. The peak main-source current of EM is 12.61\% lower than that of EL under full load, but 5.30\% higher under overload. EM releases less flywheel energy across all four load cases.
\end{abstract}

\section{Introduction}
\label{sec:introduction}

\subsection{Background and Motivation}

Supported by technological advances in power electronics and electrical machines, electrified marine propulsion and integrated power systems are increasingly adopted \cite{SulligoiAllElectricShip2016}. The propulsion system and shipboard services are supplied by a shared electrical power network in integrated power systems \cite{Bei2024ShipElectrification}. Thus, propulsion load fluctuation can affect both the propulsion system and shipboard services.

Ship manoeuvring under changing sea states challenges the ship propulsion and power supply systems as sudden increases in torque and power demand can happen \cite{DesignControlHybridPower2017}. From a mechanical perspective, the mismatch between torque demand and delivered torque can cause propulsion motor speed drops, followed by overshoots or fluctuations during speed recovery. From an electrical perspective, the maximum power response rate of the main source is limited. The mismatch between delivered power and power demand can cause the voltage deviations and current fluctuations, affecting the propulsion performance and shipboard services, potentially decreasing the overall system stability \cite{EnergyStorageSystemsShipboard2018}. 

Various control strategies have been investigated in different systems to improve system tracking, stability, and coordination under disturbances. These include disturbance observer-based control, reinforcement learning (RL), adaptive control, and distributed control and optimisation~\cite{tang2016unmatched,zezhi2024nonliner,Luo2020adap,tang2019disturbance,luo2026integrated,Onuoha2024stress,gong2025distributed,tang2026disturbance,chan2026reinforcement}. Event-triggered control has also been investigated to reduce unnecessary control updates under unknown disturbances~\cite{Bai2026EventTriggered}. 

Besides the control optimisation, the integration of energy storage systems (ESSs) provides a complementary approach. ESSs can temporarily compensate for power delivery shortages and buffer power fluctuations \cite{Luo2024ShipboardESS,ControlDevelopmentPerformanceEvaluation2018,ControlOperationShipAC2022}. The flywheel energy storage system (FESS) is a promising candidate for transient power and torque support due to its high power density, rapid response, and long cycle life \cite{ReviewFlywheelEnergyStorage20172}.

\subsection{Literature Review and Research Gap}

Depending on the energy transfer path between the flywheel and propulsion system, FESS integration can be implemented through electromechanical (EM) or purely electrical (EL) configurations. When discharging, the FESS can provide shaft-side torque support through electromechanical integration, reducing the torque required from the propulsion permanent magnet synchronous motor (PMSM). The FESS can also provide DC-bus power support through pure electrical integration, sharing the load power demand with the main source \cite{FlywheelEnergyStorageAutomotive2015}.

For electromechanical integration, Sun et al. showed improved electric-vehicle acceleration with electromechanical-FESS compared with a no-FESS configuration, without comparing electrical integration or testing under ship scenarios \cite{SunElectromechanicalFlywheel2022}. Li et al. tested an electromagnetic-coupler flywheel system that transferred energy mechanically and recovered slip power electrically \cite{DevelopmentFlywheelHybridPower2022}. In ship applications, Hou et al. showed that a battery/flywheel energy storage system buffered propulsion load fluctuations that affect the power network \cite{ControlDevelopmentPerformanceEvaluation2018}. Hou et al. also studied how future load demand and battery/flywheel power allocation determine the flywheel reference operating state \cite{ControlStrategyBatteryFlywheel2021}. In simulations, FESS reduced DC-bus voltage excursions versus no FESS \cite{MitigationEffectFlywheelEnergy2023}; coordinated storage with feedforward reduced power-sharing deviations versus no feedforward \cite{TransientPowerStabilizationMarine2025}. Xu et al. coordinated generator and battery converters to regulate DC-bus voltage and share load during simulated operating-mode changes \cite{CoordinatedControlDieselGenerators2021}. Luo et al. studied energy management and power allocation in
hybrid eVTOLs using adaptive model predictive control
\cite{luo2026integrated}. 
He et al. further investigated coupled motion and energy optimization for hydrogen hybrid UAVs with efficiency
feedback~\cite{he2026bidirectional}. Xu et al. compared sliding-mode control with PI control for a simulated capacitor-based pulsed power supply \cite{SlidingModeControlPulsed2023}. The shipboard studies by Hou, Li, Ding and Xu focus on electrical support and power control. Sun et al. compared both paths for vehicle economy. But they used different maximum energy storage values \cite{AnalysisInfluenceElectricFlywheel2024}. Read et al. examined the effectiveness of different gear selection and flywheel discharge depth on transmission efficiency and system mass in hybrid vehicles \cite{OptimisationFlywheelEnergyStorage2015}. 

From the above studies, it can be seen that studies on direct comparisons of the two integration methods under ship propulsion background, matched principal hardware, and comparable operating conditions remain limited. Previous studies mainly focus on the pure electrical (EL) integration of FESS and the ship propulsion system, or the electromechanical (EM) integration of FESS and electric vehicles. Little attention has been paid to the electromechanical integration between FESS and the ship propulsion drivetrain, and the evaluation of the comparison between EM and EL under the ship propulsion background remains limited.

\subsection{Research Questions and Contributions}

Based on this gap, this study proposed the following three research questions for the two FESS integration topologies and their associated control strategies:
\begin{itemize}
  \item \textbf{RQ1:} Under the same propulsion torque load event, how do the two integration methods affect PMSM speed deviation and the transient electromagnetic loading indicated by the actual $q$-axis current and the electromagnetic torque calculated from it?
  
  \item \textbf{RQ2:} How do the main power source output current and its transient peak differ between the two integration methods under two typical load conditions, and how do these differences relate to propulsion speed response?
  
  \item \textbf{RQ3:} Within the same evaluation window, how does the flywheel energy release $\Delta E_{\mathrm{FW}}$ vary under different working loads in the two integration methods? How do these differences relate to propulsion speed response?
\end{itemize}

The main contributions of this study are as follows:

\begin{itemize}
  \item This study establishes paired system-level simulation models with shared principal hardware limits, matched flywheel storage capacities and initial conditions, and the same four propulsion-load events.
  
  \item The propulsion response, main-source current demand, and flywheel energy release are compared using unified metrics and corresponding evaluation windows. The speed and energy comparisons cover 30\%, 60\%, and 100\% loads, and a 50-ms 200\% overload followed by a 100\% load. Current and electromagnetic-torque comparisons focus on the full-load and overload to full load cases.
  
  \item This study analyses the shaft-side torque and DC-side branch currents to discuss the response differences and the trade-offs, using propulsion speed deviation, main-source current, and flywheel energy release under the adopted topology and control configurations.
\end{itemize}

The remainder of this paper is organized as follows: Section \ref{sec:Methodology} describes the model setup, control strategies, and evaluation methods. Section \ref{sec:results} presents the simulation results. Section \ref{sec:discussion} discusses the performance trade-offs and model limitations, and Section \ref{sec:conclusion} concludes the paper. Finally, the references are attached.

\section{Methodology and Modeling}
\label{sec:Methodology}
\subsection{System Configurations and Comparison Framework}

This study uses a paired system-level simulation configuration to compare the performance of electromechanical (EM) and pure electrical (EL) FESS integration methods under the same load event. The two models have matched principal active-component ratings, flywheel storage parameters, propulsion-load demand, nominal DC-bus condition, and standard data-processing procedures. The comparison covers each topology and its associated control strategy.

\begin{figure}[!htbp]
    \centering

    \begin{subfigure}[t]{\linewidth}
        \centering
        \includegraphics[width=\linewidth]
        {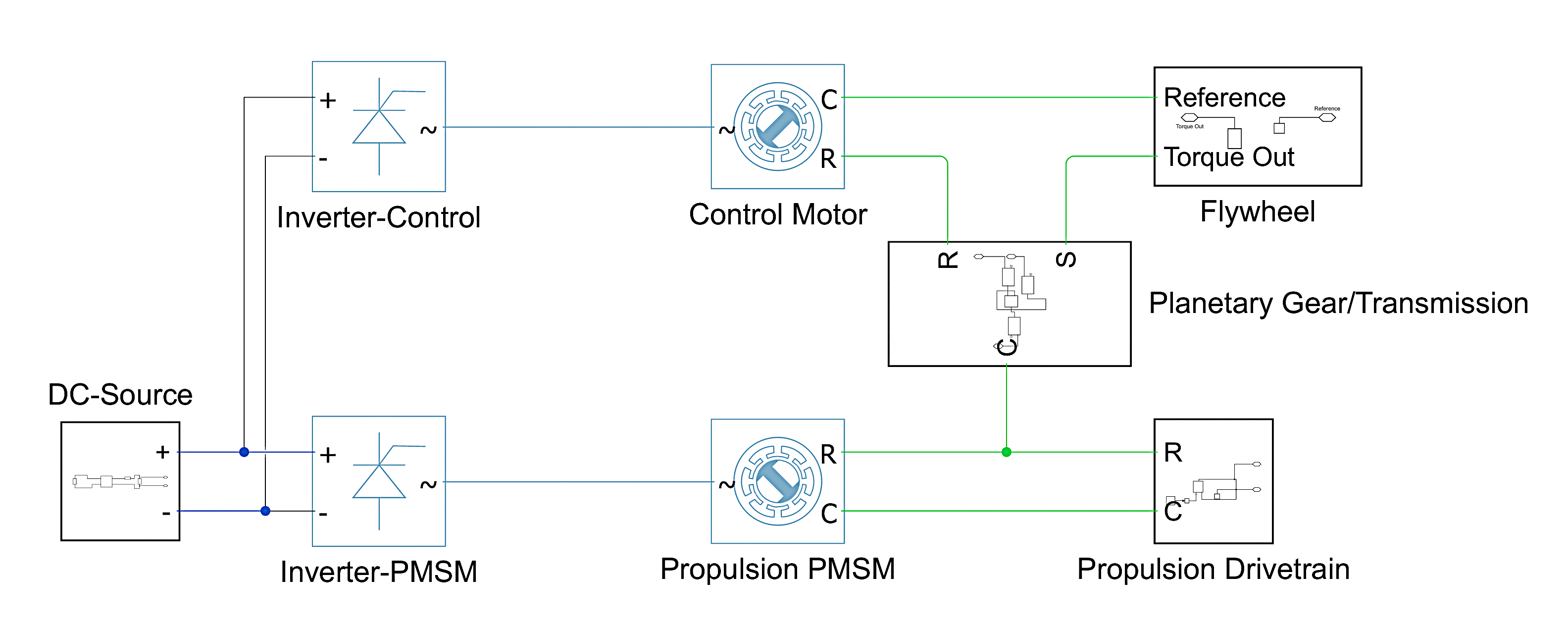}
        \caption{Electromechanical integration topology.}
        \label{fig:EM_topology}
    \end{subfigure}

    \medskip

    \begin{subfigure}[t]{\linewidth}
        \centering
        \includegraphics[width=\linewidth]
        {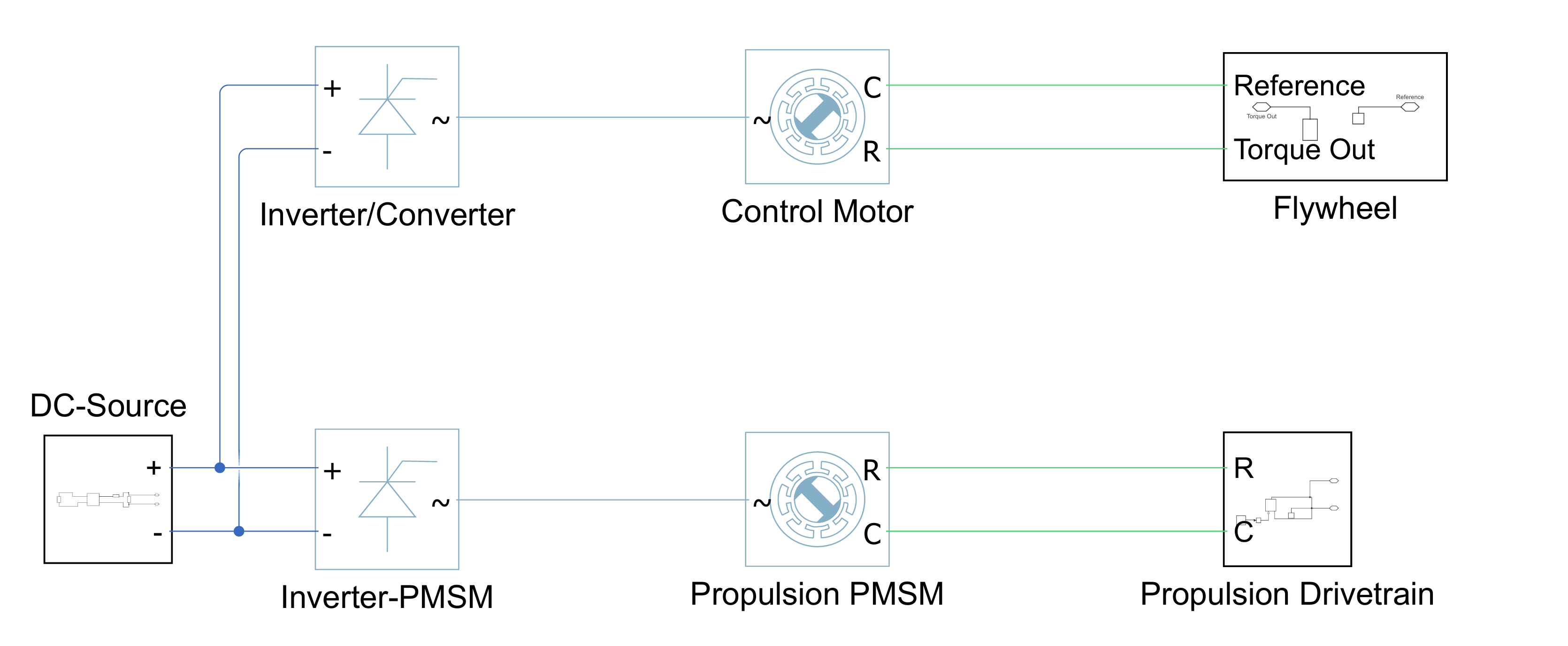}
        \caption{Pure electrical integration topology.}
        \label{fig:EL_topology}
    \end{subfigure}

    \caption{Topology diagrams of two FESS integrated structures.}
    \label{fig:two_topology}
\end{figure}

As shown in Figure \ref{fig:EM_topology}, the electromechanical model uses a planetary gear to connect the FESS with the propulsion shaft mechanically. In contrast, as shown in Figure \ref{fig:EL_topology}, the pure electrical integration model connects the FESS to the DC-bus through the T500 motor as a generator. In EL, the T3000 PMSM provides all required torque.

The main-source module includes the electrical source, DC/DC converter and resistor-capacitor (RC) branch. Its output current is defined as the total load current, $I_{\mathrm{LOAD}}$, at the interface with the PMSM and FESS branches.

\subsection{Governing Equations}

\label{subsec:governing_equations}

The kinetic energy stored by the flywheel is determined by its rotational inertia and angular velocity. The following equation gives the standard flywheel energy relationship \cite{ReviewFlywheelEnergyStorage2022,ReviewFlywheelEnergyStorage20172}.

\begin{equation}
\label{eq:flywheel_energy}
\begin{aligned}
E_{\mathrm{FW}}
&= \frac{1}{2}J\omega_{\mathrm{FW}}^{2},
\\
\mathrm{SOE}
&= \frac{E_{\mathrm{FW}}}{E_{\mathrm{FW,max}}}
= \frac{\omega_{\mathrm{FW}}^{2}}
       {\omega_{\mathrm{FW,max}}^{2}},
\\
\Delta E_{\mathrm{FW}}
&= \frac{1}{2}J
\left(
\omega_{\mathrm{FW},0}^{2}
-
\omega_{\mathrm{FW},1}^{2}
\right).
\end{aligned}
\end{equation}

Here, $J$ is the equivalent flywheel inertia and $\omega_{\mathrm{FW}}$ is the flywheel angular velocity. Subscripts 0 and 1 denote the initial and final states used to evaluate flywheel energy release, while max denotes the maximum allowed speed. SOE denotes the state of energy.

In the electromechanical integration model of this study, the planetary gear has an equivalent tooth-number ratio of $N_R/N_S=2$. Substituting this ratio into the kinematic equation gives \cite{FeasibilityAnalysisPerformanceEvaluation2018,ArchitecturesPlanetaryHybridPowertrain2020}

\begin{equation}
\label{eq:planetary_kinematics}
3\omega_C = \omega_S + 2\omega_R.
\end{equation}

The subscripts $S$, $R$ and $C$ denote the Sun, Ring and Carrier, respectively.

The propulsion shaft dynamics follow a torque balance \cite{DevelopmentMultiphysicsRealTime2020}. For the present comparison, this balance includes the mechanical FESS support torque, which can be approximated as

\begin{equation}
\label{eq:shaft_dynamics}
J_{\mathrm{eq}}
\frac{d\omega_{\mathrm{shaft}}}{dt}
=
T_{\mathrm{PMSM}}
+
T_{\mathrm{FESS}}
-
T_{\mathrm{load}}
-
T_{\mathrm{loss}}.
\end{equation}

Here, $J_{\mathrm{eq}}$ and $\omega_{\mathrm{shaft}}$ are the equivalent shaft inertia and angular velocity. All torques are referred to the propulsion shaft: $T_{\mathrm{PMSM}}$ is the PMSM torque, $T_{\mathrm{FESS}}$ is the mechanical FESS support torque, and $T_{\mathrm{load}}$ and $T_{\mathrm{loss}}$ are the load and loss torques. For EL, $T_{\mathrm{FESS}}=0$.

For the PMSM parameterization used in this study, $L_d=L_q$. So the reluctance-torque term disappears, and the equation simplifies to \cite{Zwierzewicz2022Optimal}

\begin{equation}
\label{eq:pmsm_torque}
T_e = \frac{3}{2}p\psi_f i_q,
\end{equation}

where $p$ is the number of pole pairs, $\psi_f$ is the permanent-magnet flux linkage, and $i_q$ is the $q$-axis current.

At the main-source module output, $I_{\mathrm{LOAD}}=I_{\mathrm{PMSM,DC}}+I_{\mathrm{FESS,DC}}$, where positive branch current denotes power drawn from the DC-bus and negative current denotes power fed back to it.

\subsection{Control Strategies and Load Handover}
\label{subsec:control_handover}

Both models use the Stateflow module to control the different modes of FESS, such as standby, charging, discharging, torque support, and load handover. The speed proportional-integral (PI) controller generates the torque demand from the difference between the PMSM speed reference and the measured speed. The current PI controllers further control the d/q currents and the on-off state of insulated-gate bipolar transistor (IGBT) bridges through the pulse-width modulation (PWM) signal. The torque-to-current conversion follows Eq.(\ref{eq:pmsm_torque}). Both models use a 0.01s pre-activation interval before the actual load is applied.

The supervisory T500 and PMSM torque commands are limited to 595 and 2390 N$\cdot$m, respectively, based on the Danfoss machine data and the adopted operating points \cite{DanfossT500, DanfossT3000}. Their derivation and the parameter sources are given in Section \ref{subsec:parameters_simulation}.

For EM, the initial FESS load share is set to 40\%. The handover progress and commanded shares are defined as

\begin{equation}
\label{eq:load_handover}
\begin{aligned}
X_{\mathrm{handover}}
&=
\min\left(
\frac{t_{\mathrm{elapsed}}}{T_{\mathrm{handover}}},1
\right),
\\
K_{\mathrm{FESS}}
&=
0.40(1-X_{\mathrm{handover}}),
\\
K_{\mathrm{PMSM}}
&=
1-K_{\mathrm{FESS}},
\end{aligned}
\end{equation}

where $t_{\mathrm{elapsed}}$ is the elapsed time after handover starts and $T_{\mathrm{handover}}=1$s. These shares are applied to the instantaneous load torque. The T500 torque request is obtained by dividing the allocated shaft torque by the transmission coefficient $K_{\mathrm{Sun\ to\ PMSM}}=1.632455532$. As a result, the initial share is a command before saturation, and the PMSM will carry the full steady-state propulsion load after the handover ends.

The pure electrical integration model uses approximately the same linear fading-out principle. During discharge, its power request follows $P_{\mathrm{req}}=P_0(1-X_{\mathrm{handover}})$, with $P_0=60.07$, $120.13$, $124.90$ and $124.90$ kW for the 30\%, 60\%, 100\% and 50-ms 200\% overload cases, respectively. The requests for the 30\% and 60\% cases correspond to approximately 40\% of their nominal load power, while the requests for the full-load and overload cases are capped at 124.90 kW based on the T500 power rating.

During support, both models add a speed-PI correction limited to approximately $\pm120 $N$\cdot$m. Both models limit the PMSM torque-command slew rate to $\pm239000 $N$\cdot$m/s and the $q$-axis current reference to $\pm1050$A. These reference limits do not directly bound measured transient peaks.

\subsection{Key Parameters and Simulation Settings}
\label{subsec:parameters_simulation}

Two systems use the Danfoss EM-PMI540-T3000 PMSM as the propulsion motor and take the official datasheet as the main reference source \cite{DanfossT3000}. The EM-PMI540-T3000 series has been used for propulsion on the offshore wind-service vessel \textit{MHO Boreas}~\cite{MHOBoreasSpecs}.

Both FESS integration models use the Danfoss EM-PMI375-T500 as the hardware reference for the flywheel-side control motor/generator. The T500 series is also available with marine classification options \cite{DanfossT500}.

The adopted propulsion operating point of 500 kW and 2000rpm gives $T=P/\omega=2387.32 $N$\cdot$m, rounded to 2390 N$\cdot$m. The T500 continuous torque of 596N $\cdot$m is conservatively rounded to 595N$\cdot$m for the EM supervisory command.

The flux linkage can be expressed as

\begin{equation}
\label{eq:flux_linkage_derivation}
\psi_f
=
\frac{E_{\mathrm{LL,rms}}/n}
{\sqrt{3/2}\,p(2\pi/60)},
\qquad
K_t=\frac{3}{2}p\psi_f,
\end{equation}

where $E_{\mathrm{LL,rms}}$ is the line-to-line RMS back electromotive force and $n$ is the mechanical speed in rpm. $K_t$ is the electromagnetic torque constant in N$\cdot$m/A, relating the electromagnetic torque to the $q$-axis current through $T_e=K_t i_q$. The values of $R_s$, $L_d$ and $L_q$ are engineering-equivalent modelling parameters. Table \ref{tab:machine_parameters} summarises the adopted machine parameters, while Table \ref{tab:system_simulation_parameters} lists the shared system parameters and simulation settings.

\begin{table}[!htbp]
    \centering

    \begin{minipage}[t]{\linewidth}
        \vspace{0pt}
        \centering
        \caption{Adopted machine parameters.}
        \label{tab:machine_parameters}
        \small
        \setlength{\tabcolsep}{3pt}
        \renewcommand{\arraystretch}{1.0}

        \begin{tabular*}{\linewidth}
        {@{\extracolsep{\fill}}lcc@{}}
            \toprule
            Parameter & T3000 & T500 \\
            \midrule
            Operating power (kW)
            & 500 & 125 \\

            Reference speed (rpm)
            & 2000 & 2000 \\

            Pole pairs, $p$
            & 8 & 6 \\

            $E_{\mathrm{LL,rms}}/n$ (V/rpm)
            & 0.25 & 0.28 \\

            Flux linkage, $\psi_f$ (Wb)
            & 0.244 & 0.36386 \\

            Resistance, $R_s$ ($\Omega$)
            & 0.010 & 0.043 \\

            Inductance, $L_d$ (mH)
            & 0.10 & 0.60 \\

            Inductance, $L_q$ (mH)
            & 0.10 & 0.60 \\
            \bottomrule
        \end{tabular*}
    \end{minipage}

    \medskip

    \begin{minipage}[t]{\linewidth}
        \vspace{0pt}
        \centering
        \caption{System and simulation settings.}
        \label{tab:system_simulation_parameters}
        \small
        \setlength{\tabcolsep}{3pt}
        \renewcommand{\arraystretch}{1.0}

        \begin{tabular*}{\linewidth}
        {@{\extracolsep{\fill}}lc@{}}
            \toprule
            Parameter & EM and EL \\
            \midrule
            Flywheel inertia (kg$\cdot$m$^2$)
            & 2.4 \\

            Flywheel target speed (rpm)
            & 6000 \\

            Nominal DC voltage (V)
            & 1000 \\

            DC-link capacitance (mF)
            & 75 \\

            DC-side resistance (m$\Omega$)
            & 6 \\

            DC/DC time constant (ms)
            & 5 \\

            DC/DC rated efficiency (\%)
            & 98.00 \\

            DC/DC Droop control
            & Disabled \\

            PWM frequency (kHz)
            & 8 \\

            Global time step ($\mu$s)
            & 0.5 \\

            Response logging interval ($\mu$s)
            & 10 \\
            \bottomrule
        \end{tabular*}
    \end{minipage}

\end{table}

\subsection{Test Cases and Evaluation Metrics}
\label{sec:evaluation_metrics}

This study uses the same sudden torque load to evaluate and compare the two models. All cases start from a pre-load of 100 N$\cdot$m. Four cases are considered: 30\%, 60\% and 100\% torque loads of 717, 1434 and 2390 N$\cdot$m, respectively, and a 50-ms 200\% overload of 4780 N$\cdot$m followed by the 100\% load.

The evaluation window extends from 0.5s before the actual load step to 1.5s afterwards and is shifted to 0-2s. The load step therefore occurs at 0.5s. For speed and voltage, the maximum drops are the differences between their respective mean values during 0–0.5 s and minimum values during 0.5–2 s. The speed integral absolute error is defined as

\begin{equation}
\label{eq:speed_iae}
\mathrm{IAE}_n
=
\int_{0}^{2\,\mathrm{s}}
\left|n_{\mathrm{ref}}-n(t)\right|\,dt,
\qquad
n_{\mathrm{ref}}=2000~\mathrm{rpm},
\end{equation}
with units of rpm$\cdot$s.

The current and electromagnetic-torque peak magnitudes in Table \ref{tab:performance_comparison} are evaluated over 0.5-0.6s. This is a 0.1s window that starts from the load-application reference time point. The initial 0.1s in the following sections refers to this same window. This study calculates the electromagnetic torque from the actual $q$-axis current using Eq.(\ref{eq:pmsm_torque}), and we assess the flywheel energy release using Eq.(\ref{eq:flywheel_energy}) in the 0-2s evaluation window. The FESS mechanical-power peak is also obtained from this window. The mean FESS mechanical output power is calculated through the 1s handover period of 0.5 to 1.5s. Plot zooming does not change the statistical windows.

In the data processing step, we calculate the numerical metrics from the unaveraged records containing 200000 sampling points. We also extract time-series data and further process them using 100-point non-overlapping interval averaging. This averaging is used only for plotting. For each metric $M$, we calculate the percentage change relative to EL as $(M_{\mathrm{EM}}-M_{\mathrm{EL}})/M_{\mathrm{EL}}\times100\%$.

\section{Simulation Results}

\label{sec:results}

This section compares the dynamic responses of EM and EL under 100\%, 30\%, and 60\% torque loads, and a 50-ms 200\% overload followed by a 100\% torque load. The comparison mainly focuses on the PMSM rotational speed, flywheel mechanical power output, PMSM q-axis current as a reflection of propulsion PMSM burden, and the DC-side response.

The statistics and data processing follow Section \ref{sec:evaluation_metrics}. The raw data peaks may differ from those visible in the plotted curves.

Table \ref{tab:performance_comparison} shows that under the 100\% rated torque load and 200\% short-time overload, EM's maximum speed drop, speed IAE, peak q-axis current, and peak electromagnetic torque are all lower than those of EL. 

The DC-side performance varies with the different working load. Under rated load, EM has a lower main-source current peak and a smaller maximum DC-bus voltage drop than EL. However, under short-time overload, EL has lower values for both metrics than EM.

\begin{table}[!htbp]
    \centering
    \caption{Quantitative comparison of EM and EL
    performance under rated-load and short-duration
    overload conditions.}
    \label{tab:performance_comparison}

    \small
    \setlength{\tabcolsep}{3pt}

    \resizebox{\linewidth}{!}{%
    \begin{tabular}{@{}lrrr@{}}
        \toprule

        \multicolumn{4}{c}{100\% Load} \\

        \midrule
        Parameter & EM & EL & Change (\%) \\
        \midrule

        Maximum PMSM Speed Drop (rpm)
        & 9.95 & 18.41 & $-45.95\%$ \\

        Speed IAE (0-2 s, rpm$\cdot$s)
        & 0.38 & 0.91 & $-58.24\%$ \\

        Peak PMSM electromagnetic torque (N$\cdot$m)
        & 2022.68 & 3028.91 & $-33.22\%$ \\

        Peak PMSM $q$-axis current (A)
        & 690.81 & 1034.46 & $-33.22\%$ \\

        Peak main-source current (A)
        & 858.58 & 982.47 & $-12.61\%$ \\

        Maximum DC-bus voltage drop (V)
        & 1.50 & 1.65 & $-9.09\%$ \\

        \midrule

        \multicolumn{4}{c}{200\% Overload to 100\%} \\

        \midrule
        Parameter & EM & EL & Change (\%) \\
        \midrule

        Maximum PMSM Speed Drop (rpm)
        & 81.93 & 138.52 & $-40.85\%$ \\

        Speed IAE (0-2 s, rpm$\cdot$s)
        & 34.38 & 62.36 & $-44.87\%$ \\

        Peak PMSM electromagnetic torque (N$\cdot$m)
        & 3060.35 & 3716.50 & $-17.66\%$ \\

        Peak PMSM $q$-axis current (A)
        & 1045.20 & 1269.30 & $-17.66\%$ \\

        Peak main-source current (A)
        & 1232.04 & 1170.02 & $+5.30\%$ \\

        Maximum DC-bus voltage drop (V)
        & 2.20 & 2.14 & $+2.80\%$ \\

        \bottomrule
    \end{tabular}%
    }
\end{table}

\subsection{Full-Load PMSM Speed Response}

\begin{figure}[!htbp]
    \centering
    \includegraphics[width=0.9 \linewidth]{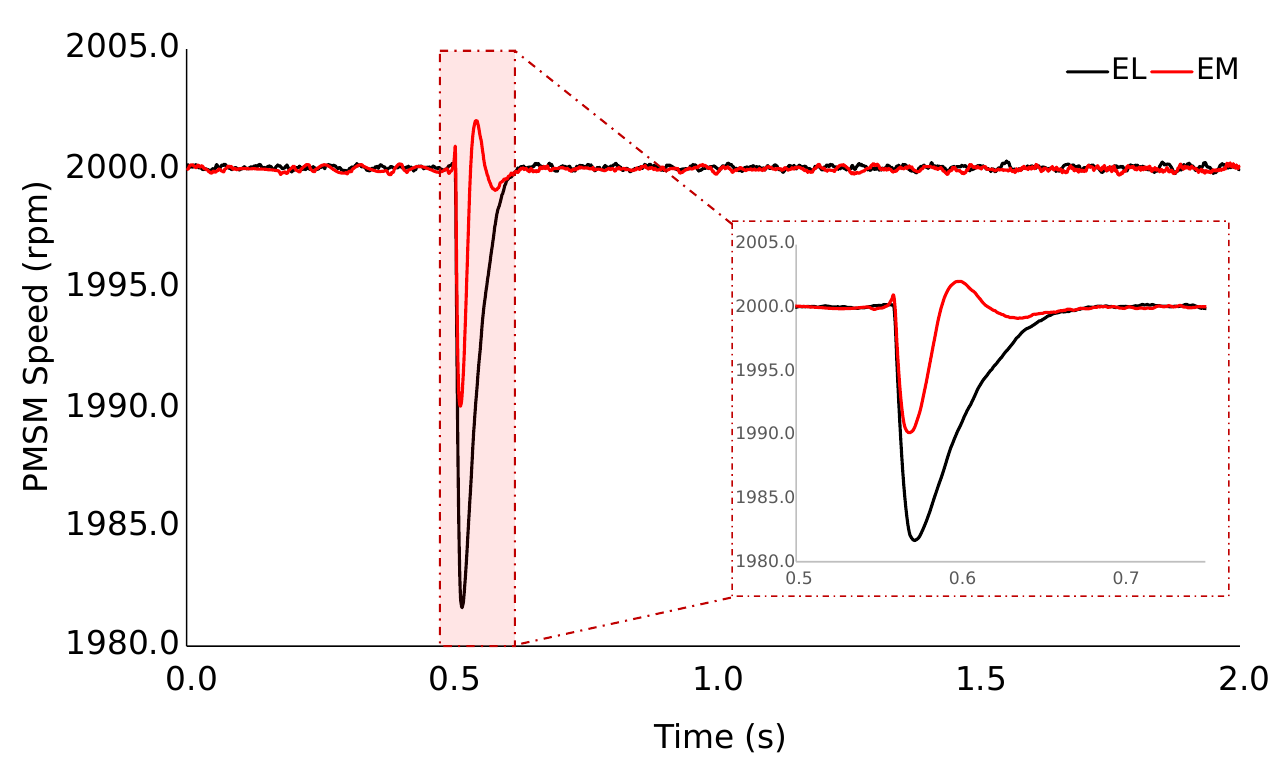}
    \caption{Full torque load PMSM speed response.}
    \label{fig:full_load_speed}
\end{figure}

Figure \ref{fig:full_load_speed} compares the PMSM speed response of EM and EL under 100\% rated torque load. When the load is applied, both models show a short-time speed drop. The maximum speed drop of EM is 9.95 rpm, while that of EL is 18.41 rpm. The speed drop of EM is approximately 45.95\% lower than that of EL.

The zoomed region shows that the speed of EM recovers more rapidly in the initial period, and shows a short duration of overshoot; both models return to around 2000 rpm. As shown in Table \ref{tab:performance_comparison}, the speed IAE of EM is $0.38\,\mathrm{rpm}\cdot\mathrm{s}$, 58.24\% lower than $0.91\,\mathrm{rpm}\cdot\mathrm{s}$ of EL. Thus, although the EM has overshoot during the speed recovery period, the maximum speed drop and the IAE over the whole assessment time windows are still lower than those of EL.

\subsection{Multi-Load PMSM Speed Response Comparison}

\begin{figure}[!htbp]
    \centering

    \begin{subfigure}[t]{\linewidth}
        \centering
        \includegraphics[width=\linewidth]
        {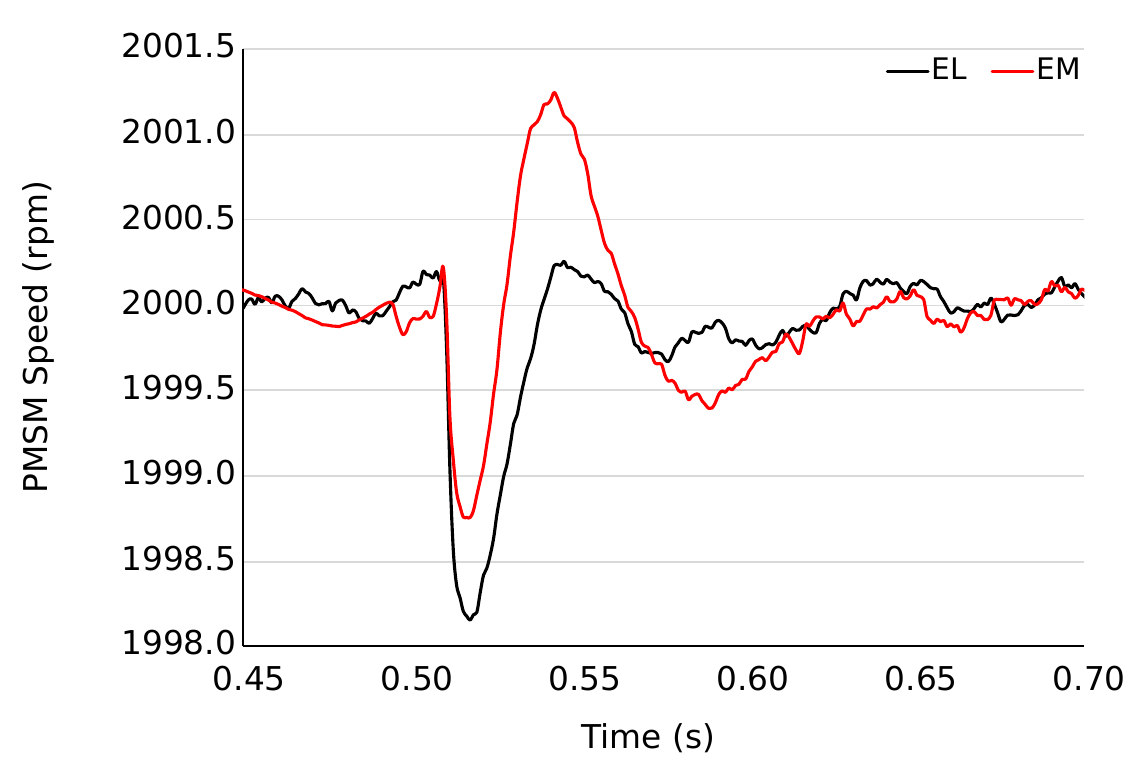}
        \caption{zoomed 30\% torque load response}
        \label{fig:speed_30}
    \end{subfigure}

    \medskip

    \begin{subfigure}[t]{\linewidth}
        \centering
        \includegraphics[width=\linewidth]
        {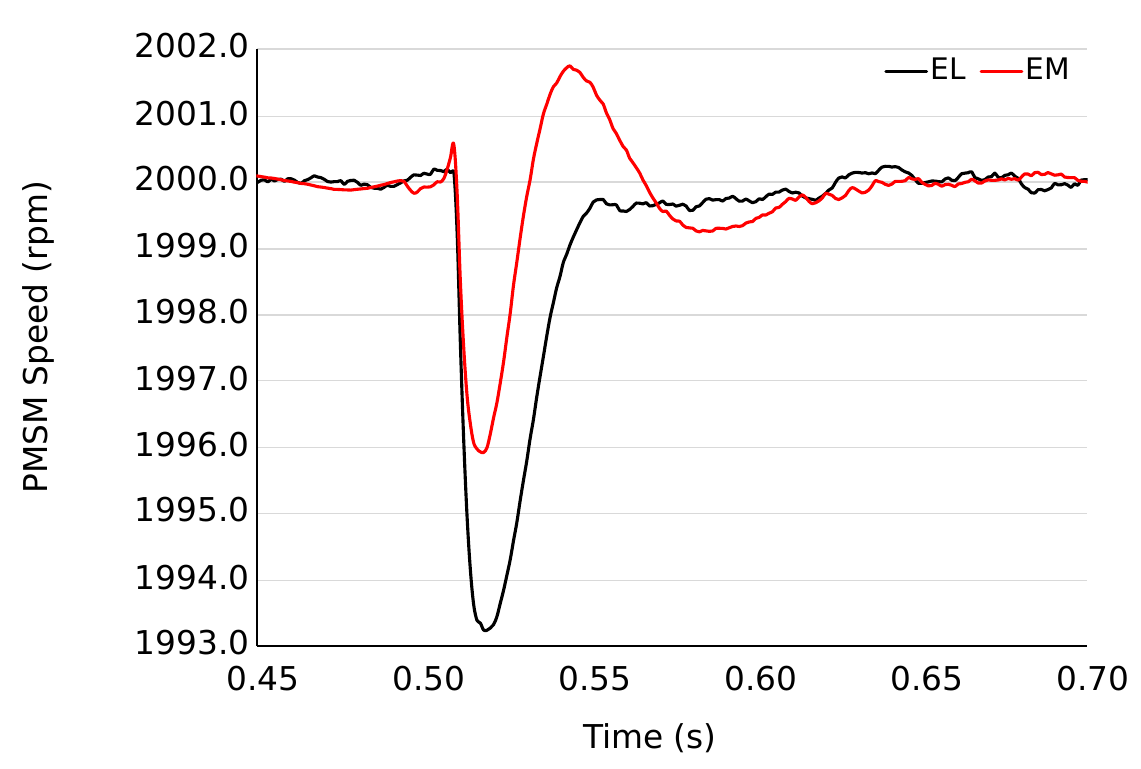}
        \caption{zoomed 60\% torque load}
        \label{fig:speed_60}
    \end{subfigure}

    \caption{PMSM speed responses
    under 30\% and 60\% torque loads.}
    \label{fig:multi_load_speed}
\end{figure}

As shown in Figure \ref{fig:multi_load_speed}, under 30\% and 60\% torque loads, the maximum speed drops of EM are 1.36 and 4.15 rpm, while those of EL are 1.90 and 6.81 rpm. EM shows a lower initial speed drop and more rapid initial speed recovery, but the following overshoot is larger than that of EL.

\begin{figure}[!htbp]
    \centering
    \includegraphics[width=0.9\linewidth]
    {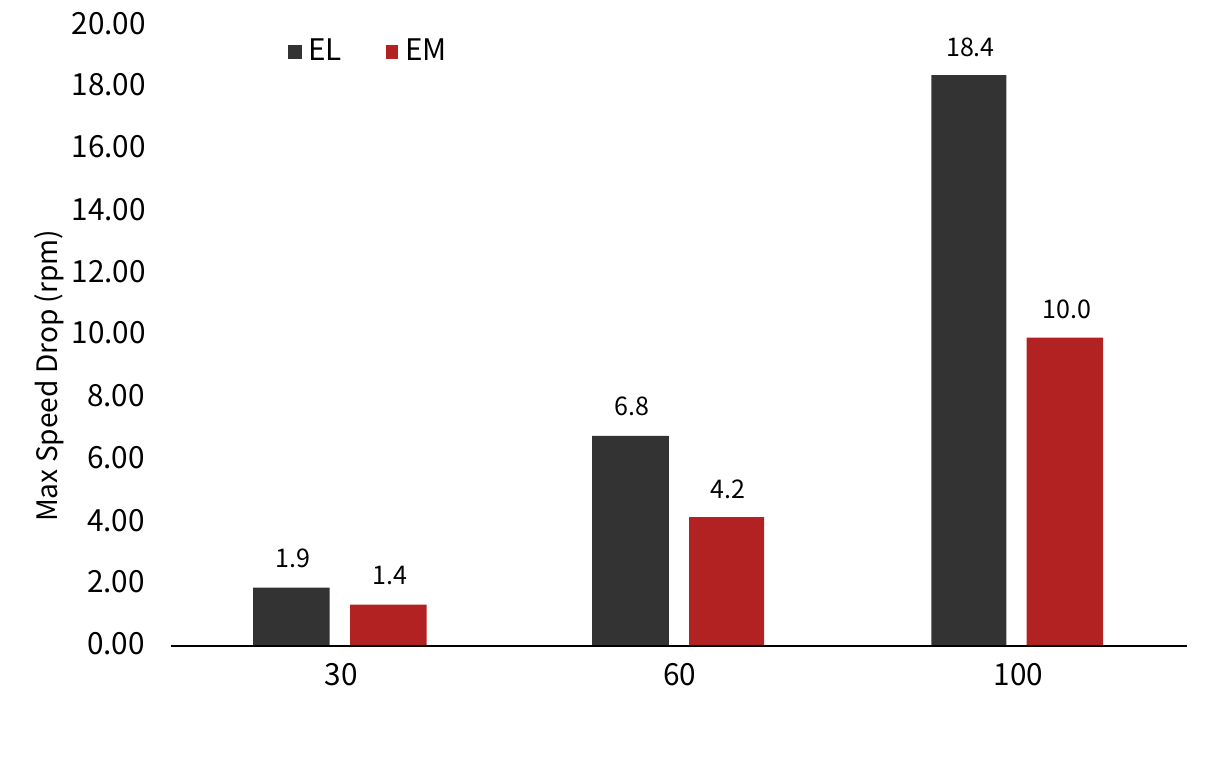}

    \caption{Maximum PMSM speed drops of EM and EL at 30\%, 60\%, and 100\% of the full-load torque.}
    \label{fig:multi_load_speed_drop}
\end{figure}

Figure \ref{fig:multi_load_speed_drop} further shows that as the torque load increases from 30\% to 100\%, the maximum speed drops of both models increase, and the difference between the two models increases. Compared to EL, the speed drop of EM under 30\%, 60\%, and 100\% torque load is 28.42\%, 39.06\%, and 45.95\% lower, respectively. This result indicates that at the three load levels compared, the relative improvement of EM in the maximum speed drop increases with increasing load.

\subsection{FESS Mechanical Power Output and q-Axis Current Response}

\begin{figure}[!htbp]
    \centering

    \begin{subfigure}[t]{\linewidth}
        \centering
        \includegraphics[width=\linewidth]
        {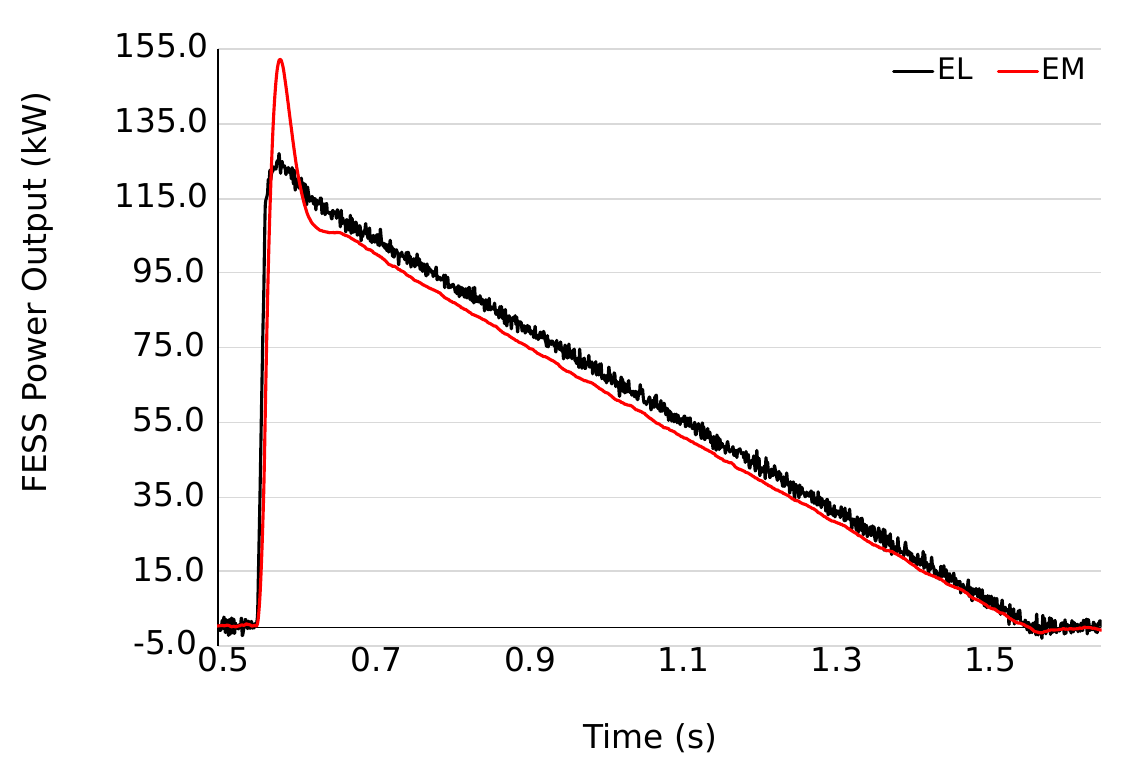}
        \caption{Mechanical power output at the flywheel shaft.}
        \label{fig:fess_power}
    \end{subfigure}

    \medskip

    \begin{subfigure}[t]{\linewidth}
        \centering
        \includegraphics[width=\linewidth]
        {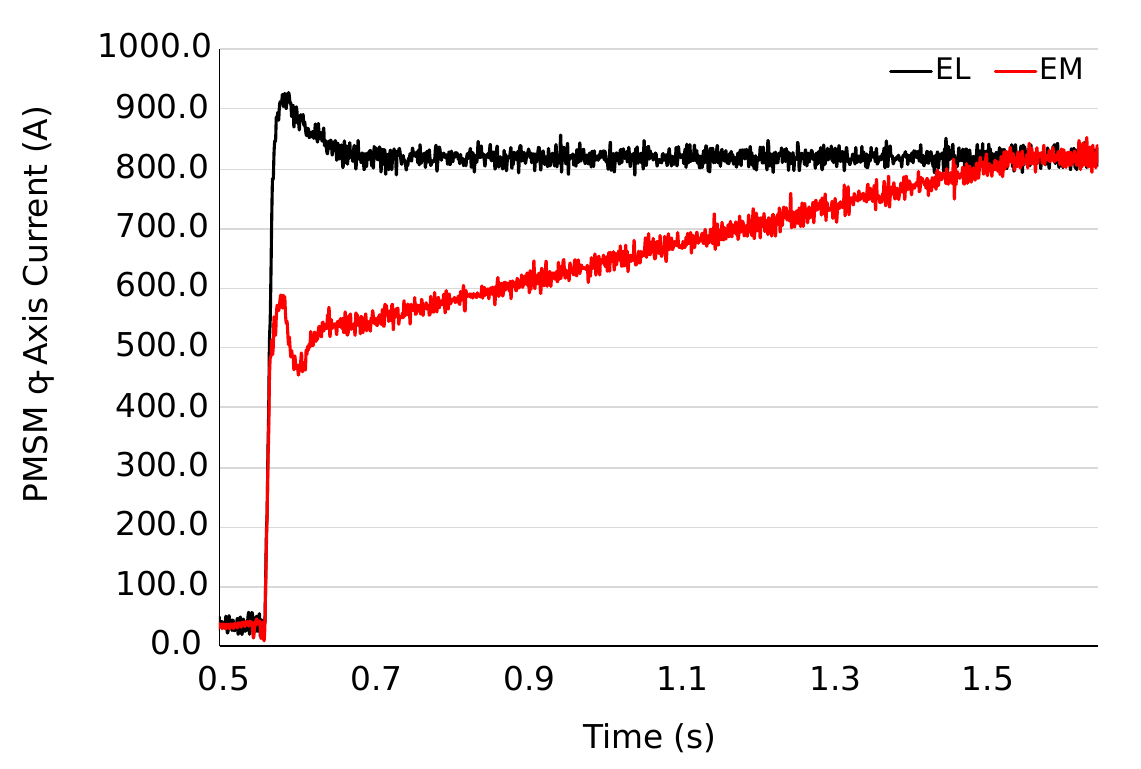}
        \caption{PMSM $q$-axis current.}
        \label{fig:iq_100}
    \end{subfigure}

    \caption{FESS mechanical power output and PMSM
    $q$-axis current responses under the 100\% torque load.}
    \label{fig:fess_power_iq_100}
\end{figure}

Figure \ref{fig:fess_power} shows the mechanical power at the flywheel shaft, with positive values indicating power flowing out of the flywheel. The initial peak power of EM is 152.367 kW, 9.13\% higher than the 139.614 kW of EL. However, the average output powers of EM and EL during the 1s handover interval of 0.5-1.5s are 58.181 and 61.736 kW, respectively, with that of EM 5.76\% lower than that of EL. The output power of both models gradually decreases after the initial peak until the support ends. The lower average output power of EM is consistent with the lower flywheel energy release shown later.

Figure \ref{fig:iq_100} and Table \ref{tab:performance_comparison} show that the PMSM q-axis current of EL increases rapidly after the load is applied, and then remains at a relatively stable level. The q-axis current of EM is lower than that of EL during most of the flywheel support period, and increases as the support gradually fades out. Finally, it approaches the same level as that of EL. During the initial 0.1s after the load is applied, the peak $q$-axis current of EM is 690.81 A, 33.22\% lower than 1034.46 A of EL. This indicates that the two models have similar propulsion motor current levels after the support ends, but the electromagnetic burdens of EM and EL during the FESS support handover period are different.

\subsection{Main DC-Source Current and DC-Bus Voltage Response}

\begin{figure}[!htbp]
    \centering

    \begin{subfigure}[t]{\linewidth}
        \centering
        \includegraphics[width=\linewidth]
        {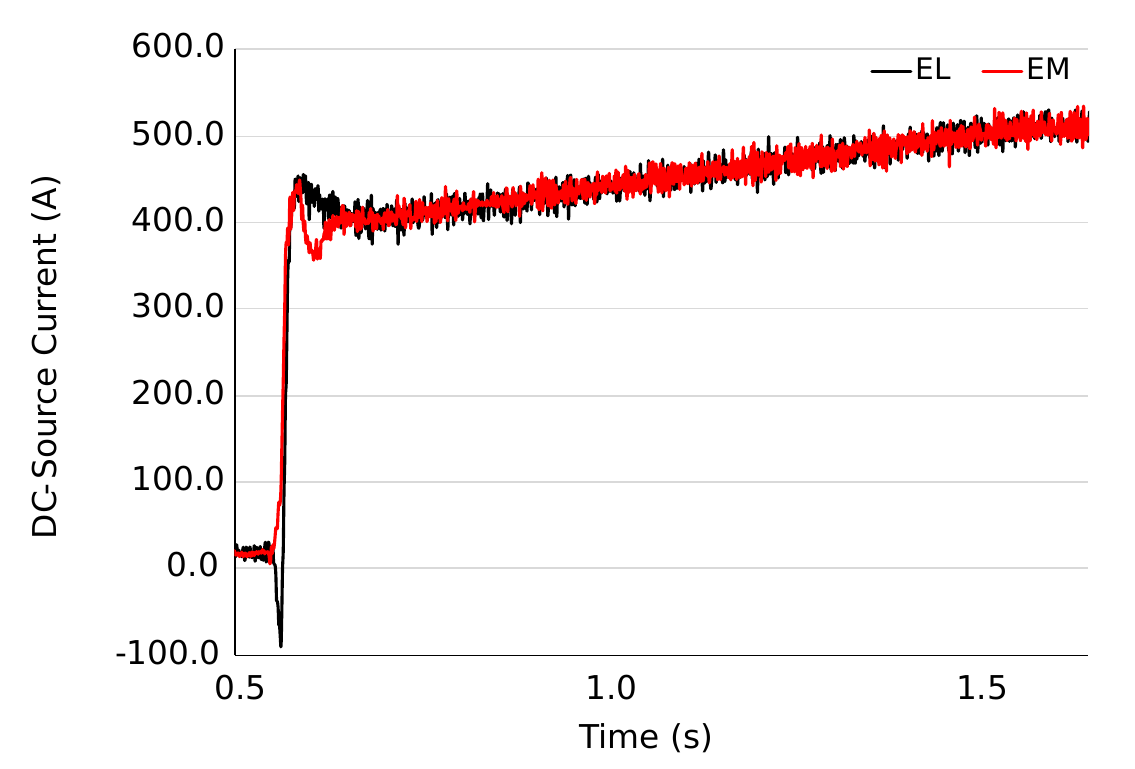}
        \caption{Main source output current.}
        \label{fig:source_current_100}
    \end{subfigure}

    \medskip

    \begin{subfigure}[t]{\linewidth}
        \centering
        \includegraphics[width=\linewidth]
        {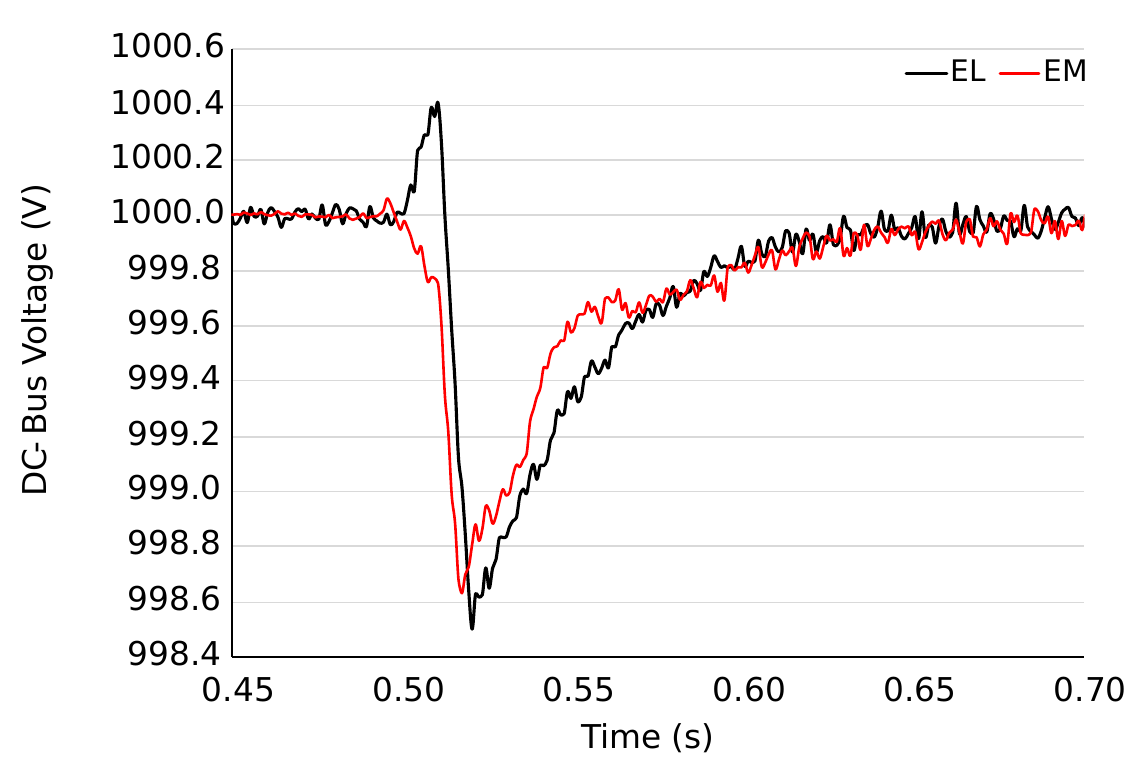}
        \caption{DC-bus voltage.}
        \label{fig:bus_voltage_100}
    \end{subfigure}

    \caption{Main DC-source current and DC-bus voltage
    responses under the 100\% torque load.}
    \label{fig:source_bus_100}
\end{figure}

Figure \ref{fig:source_current_100} compares the main-source current response under 100\% torque load. As shown in Table \ref{tab:performance_comparison}, the peak currents of EM and EL within the initial 0.1s evaluation window are 858.58 and 982.47A, respectively. EM's peak is 12.61\% lower than that of EL. After the initial transient, the main-source currents of both models gradually increase as the flywheel support fades out. At the end, the main-source currents of EM and EL reach similar levels.

Figure \ref{fig:bus_voltage_100} shows that both models have a short-time DC-bus voltage drop after the load is applied. The maximum voltage drops of EM and EL are 1.50 and 1.65 V, respectively, with EM 9.09\% lower than EL. The voltage of EM recovers more rapidly during the initial stage after the drop. Both models then return to around 1000 V, and their voltage responses gradually become closer.

\subsection{50-ms 200\% Overload to 100\% Full Load Response}

\begin{figure}[!htbp]
    \centering
    \includegraphics[width=0.9\linewidth]{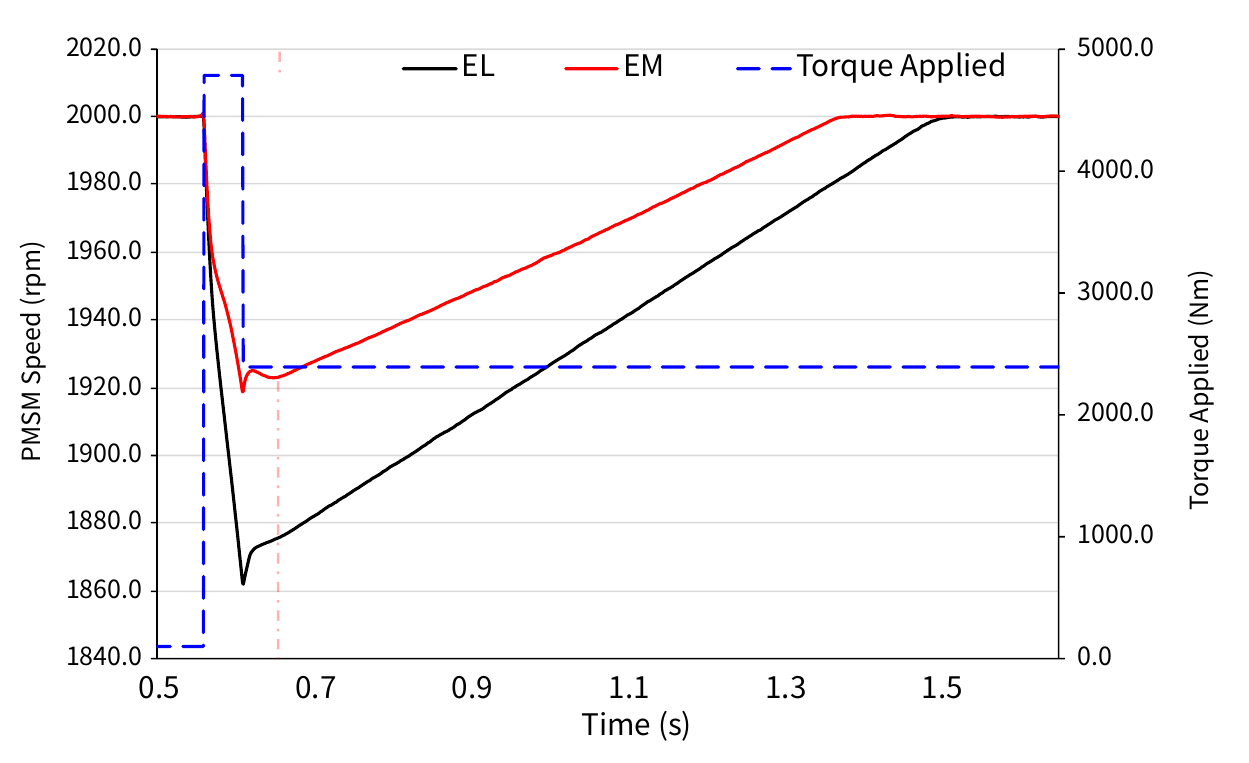}

    \caption{PMSM speed responses under a 50-ms
    200\% torque overload followed by a 100\%
    torque load. The dashed line represents
    the applied load torque; the red
dash-dotted line indicates the end of
the overload period.}

    \label{fig:overload_speed}
\end{figure}

Figure \ref{fig:overload_speed} compares the PMSM speed response under a 50-ms 200\% torque overload followed by a 100\% load. Under this overload to full load condition, the maximum speed drops of EM and EL are 81.93 and 138.52 rpm, respectively. The speed drop of EM is 40.85\% lower than that of EL. After the overload ends, the speeds of both models gradually recover, and EM returns to around 2000 rpm earlier.

As shown in Table \ref{tab:performance_comparison}, the speed IAE values of EM and EL over 0–2 s are 34.38 and 62.36 rpm $\cdot$ s, respectively, with EM 44.87\% lower than EL. However, within the initial 0.1s evaluation window, the peak main-source current of EM is 1232.04A, 5.30\% higher than the 1170.02A of EL.

\begin{figure}[!htbp]
    \centering

    \begin{subfigure}[t]{\linewidth}
        \centering
        \includegraphics[width=\linewidth]
        {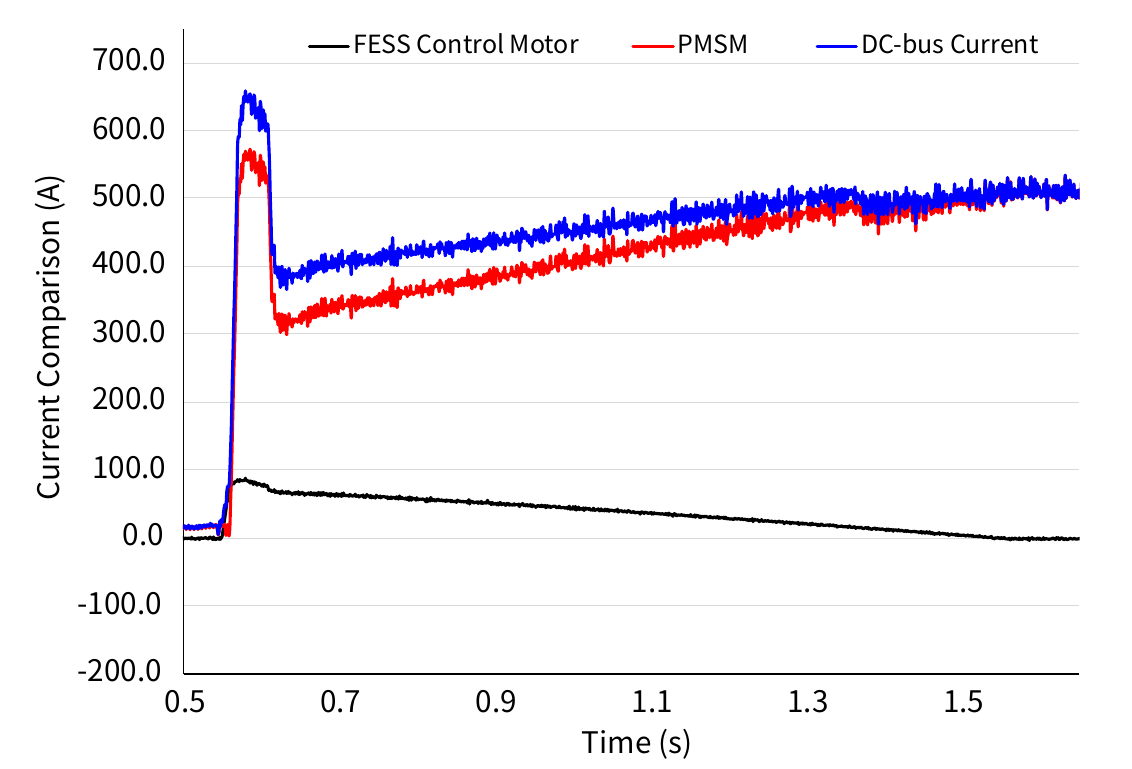}
        \caption{EM.}
        \label{fig:overload_current_em}
    \end{subfigure}

    \medskip

    \begin{subfigure}[t]{\linewidth}
        \centering
        \includegraphics[width=\linewidth]
        {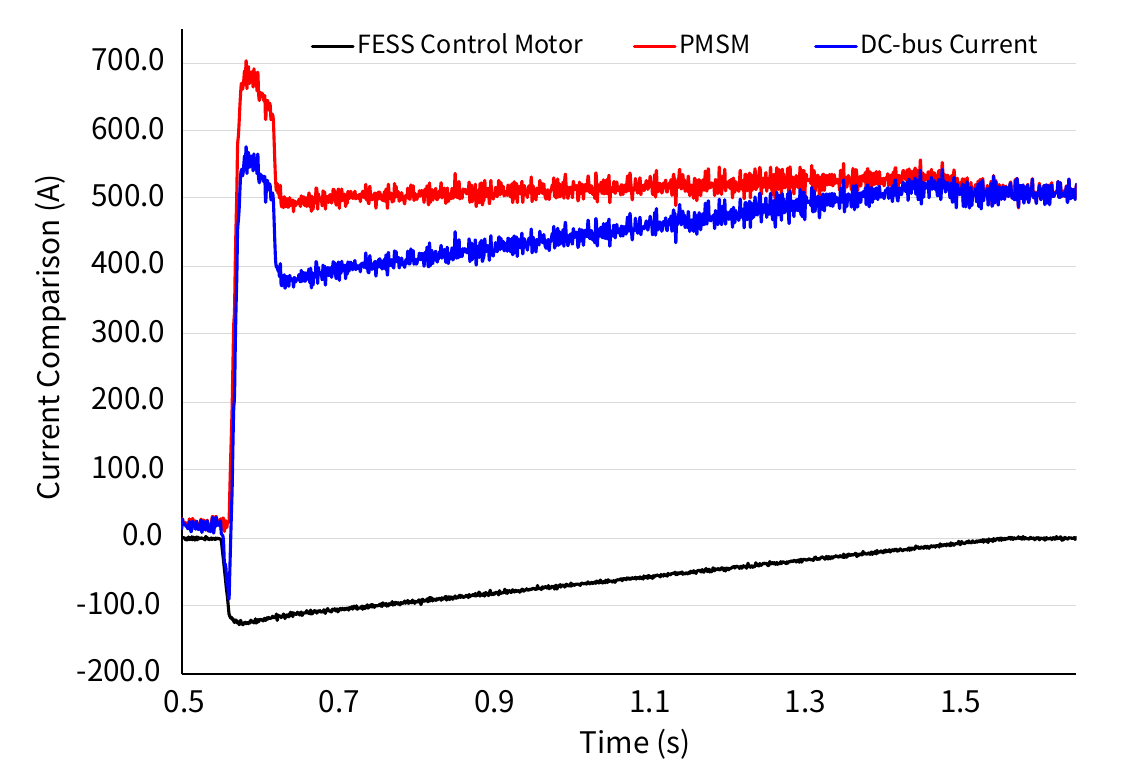}
        \caption{EL.}
        \label{fig:overload_current_el}
    \end{subfigure}

    \caption{DC-side branch currents and total load current
    under a 50-ms 200\% torque overload followed by a 100\%
    torque load. The curve labelled "DC-bus Current"
    represents the total main-source current $I_{\mathrm{LOAD}}$. The sensor is integrated on the source side of the DC-bus.
    Positive branch currents denote current drawn from the DC bus.}
    \label{fig:overload_currents}
\end{figure}

As shown in Figure \ref{fig:overload_currents}, during the overload and the following FESS support period, the FESS control motor branch of EM draws current from the DC-bus, while the FESS motor branch of EL feeds current back to the DC-bus. Thus, the total load current of EM is higher than its PMSM branch current, while that of EL is lower than its PMSM branch current. As the FESS support fades out, FESS branch currents gradually approach zero, and the total load currents of both models gradually coincide with their respective PMSM branch currents. Under the current models and control configurations, the smaller speed drop and cumulative speed deviation of EM are accompanied by a higher peak main-source current.

\subsection{Flywheel Energy Release Across Load Conditions}

\begin{figure}[!htbp]
    \centering
    \includegraphics[width=0.9\linewidth]
    {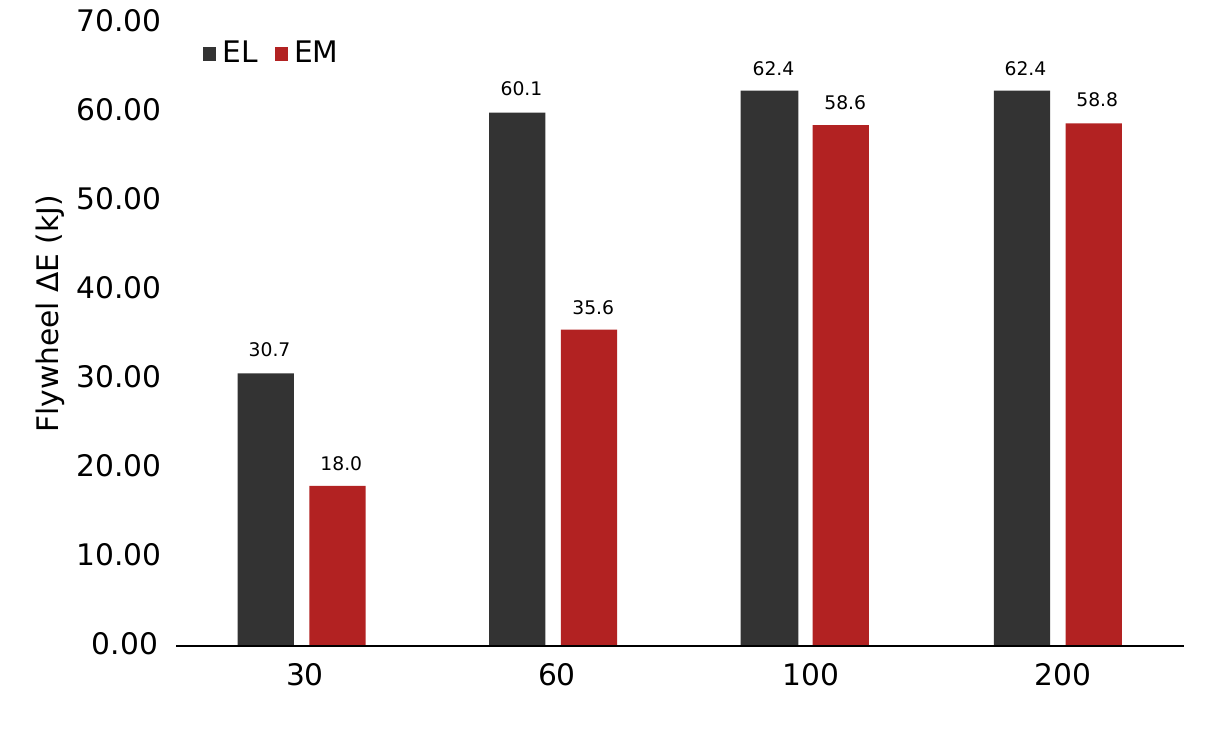}

    \caption{Comparison of flywheel kinetic energy
    release between EM and EL under four operating conditions.}

    \label{fig:flywheel_energy}
\end{figure}

Figure \ref{fig:flywheel_energy} compares the flywheel energy release under the four load conditions. Under 30\% and 60\% loads, EM releases 18.03 and 35.63 kJ, while EL releases 30.74 and 60.05 kJ, respectively. The energy release of EM is 41.35\% and 40.67\% lower than that of EL. As the load increases, the energy release of both models generally increases, but the relative difference between EM and EL gradually decreases.

Under 100\% load and short-time overload, EM releases 58.55 and 58.82 kJ, respectively, while EL releases 62.36 kJ under both conditions. The energy release of EM is 6.11\% and 5.68\% lower than that of EL, respectively. Compared with the full-load case, the 50-ms overload case shows larger PMSM speed drops, while flywheel energy release increases by 0.27 kJ for EM and remains unchanged for EL at the reported precision.

\section{Discussion}

\label{sec:discussion}

Under all four tested load cases, EM shows smaller maximum PMSM speed drops than EL. Table \ref{tab:performance_comparison} also shows that EM has lower speed IAE under full load and overload than EL. This is consistent with the support path and torque distribution in the two integration methods. The EM provides direct mechanical torque support and gradually shifts the torque fully to the PMSM, and directly reduces the torque burden of the PMSM. In contrast, the EL injects electrical power into the DC bus, but the PMSM still provides the full required torque alone. 

The lower q-axis current of the EM's PMSM is also consistent with this torque distribution, and the torque response during load handover period depends on the control strategy. Thus, compared to EL, the speed drop improvement of EM is the effect of the integration topology and control strategy.

However, a better speed response does not necessarily indicate a lower current transient burden on the main source. As shown in Table \ref{tab:performance_comparison}, under short-time overload, the peak PMSM q-axis current of EM is 17.66\% lower than that of EL, but its peak main-source current is 5.30\% higher. All these current peaks are taken from the 0.1 s window after the load is applied. Figure \ref{fig:overload_currents} explains this trade-off through the current distribution of two branches. When overload happens, the speed control motor of EM draws extra current from the DC-bus to provide control torque in order to coordinate the FESS and the PMSM, and this extra current adds to the PMSM branch current, causing a higher main source current. In contrast, the flywheel motor of EL acts as a generator when discharging and feeds current back to the DC-bus. This current feedback can offset part of the PMSM current demand and reduce the main source current burden. Under overload, the maximum DC-bus voltage drops of EM and EL are 2.20 and 2.14V, respectively, and the difference is small. Thus, although the EM has an advantage in the speed response, it still needs to be evaluated together with the main-source module's ability to handle the transient current burdens, which can be reduced by EL.

Figure \ref{fig:flywheel_energy} shows that the difference in flywheel energy release between EM and EL depends on the load. Under 30\% and 60\% loads, EM releases 41.35\% and 40.67\% less energy than EL, respectively; under full load and 50-ms overload, these differences are 6.11\% and 5.68\%, respectively. The energy and speed results show that the smaller speed drop of EM under light load is not accompanied by more flywheel energy release. This indicates that speed support performance cannot be evaluated only by the amount of FESS energy released. Besides, the energy release of both models under a 50-ms overload is close to that under full load, although the overload causes a larger speed deviation. Thus, the PMSM speed deviation and the cumulative energy release over the 0–2 s evaluation window should be evaluated separately. However, the flywheel energy-release metric does not quantify the energy supplied by the main source, changes in other stored energy, or system losses. This metric alone cannot show that EM has lower total system energy consumption or higher efficiency. An assessment of system efficiency also needs to account for motor, converter and mechanical losses \cite{PerformanceLossAnalysisSquirrel2019,AnalysisStandbyLossesCharging2020}.

The two models use different prerequisite control strategies depending on model structure, so the effects of topology and control on the results cannot yet be fully separated. Future research could test the model robustness through parameter and control sensitivity analysis, and further examine the charging and discharging performance under repeated loads, and verify the dynamic response and losses of the real system through real-scenario experiments. Reinforcement learning and adaptive dynamic 
programming could also be explored to optimize control 
strategies under uncertain operating 
conditions~\cite{chan2026reinforcement}. Future work could replace the present main-source model with models of cleaner power sources, such as fuel cells. Fuel-cell health management could also use data-driven remaining-useful-life prediction~\cite{zhang2024tabnet,tang2025temporal}.

\section{Conclusion}

\label{sec:conclusion}

This study uses a paired system-level simulation approach to compare electromechanical (EM) and pure electrical (EL) FESS integration models, each with its associated control strategy, within the same ship-propulsion transient under four load conditions. For 100\% full torque load and a 50-ms 200\% overload followed by full load, the maximum speed drops of EM are 45.95\% and 40.85\% lower than those of EL, and EM's 0-2s speed IAE values are 58.24\% and 44.87\% lower than those of EL, respectively.

Within 0.1s after the load is applied, EM's peak PMSM $q$-axis currents are 33.22\% and 17.66\% lower than those of EL at full load and overload, respectively. Its peak main-source module output current is 12.61\% lower than that of EL at full load but 5.30\% higher under overload.

EM releases 41.35\% and 40.67\% less flywheel energy than EL under 30\% and 60\% loads, respectively. However, at full load and under a 50-ms overload, EM releases only 6.11\% and 5.68\% less flywheel energy than EL, respectively. In all tested loads, EM shows smaller maximum PMSM speed drops than EL. The peak main-source module output current is lower for EM in the full-load case, but lower for EL in the 50-ms overload case.

Future work could assess robustness through parameter and control sensitivity, examine FESS operation under repeated loads, and experimentally evaluate the dynamic responses and losses of both systems. The comparison could also be extended to marine propulsion systems powered by cleaner power sources, particularly fuel cells.

\bibliographystyle{IEEEtran}
\bibliography{references}
\end{document}